\documentclass[10pt,journal]{IEEEtran}
\usepackage{graphicx}
\usepackage{amsmath}
\usepackage{xcolor}
\usepackage{setspace}
\usepackage{stfloats}
\usepackage{hyperref}
\usepackage{cite}
\usepackage{subfigure}
\usepackage{lettrine}
\definecolor{IEEEblue}{rgb}{0.2,0.3,0.7} 
\definecolor{IEEEblue1}{rgb}{0.1,0.2,0.687}
\definecolor{IEEEblue2}{rgb}{0.0,0.0,0.8}
\definecolor{IEEEblue3}{rgb}{0.3,0.4,0.9}
\usepackage{times}
\usepackage{float}
\usepackage{amssymb}

\begin{document}
 
\title{\fontsize{20.5}{20.5}\selectfont\textcolor{IEEEblue}{{Fisher Information-Assisted Wasserstein Attention Mechanism for Image Segmentation in Multiclass Fundus Lesion}}

}

\author{V. N. V. Ratna Shyam, Niladri B. Puhan 
 \thanks {V N V Ratna Shyam and Niladri B. Puhan are with the School of Electrical
Sciences, Indian Institute of Technology Bhubaneswar, 752050, India (e-mail:
{20EE01033, nbpuhan}@iitbbs.ac.in).}
\thanks{This is a preprint. The manuscript has been submitted for peer review.}}

\maketitle

\begin{abstract}
The computer-aided diagnosis framework for the early identification of diabetic retinopathy is reliant on robust automatic lesion segmentation for the accurate delineation of lesion boundaries. To address this challenging segmentation task in fundus images, we propose a novel attention mechanism that aims to enhance the dissimilarity between salient and background feature distributions in the convolutional feature space. Our approach establishes the connection between the optimal separability characteristics of Fisher information and the salient feature space associated with the complex lesions in fundus images. The finding of an optimum threshold parameter signifies that the discriminative feature locations are most accurately identifiable by maximizing the cumulative Fisher information of the salient and background feature spaces. The Wasserstein distance facilitates the derivation of a closed-form expression for attention weights by measuring the separability of intrinsic salient and background feature distributions. The symmetrical combination of the attention weights increases the Wasserstein distance by displacing the intrinsic feature distributions in opposite directions, thereby highlighting the important features while suppressing the irrelevant background information. The proposed Fisher information-assisted Wasserstein attention mechanism is seamlessly integrated into the U-Net backbone, leading to the improved segmentation performance without increasing the deep network's trainable parameters. The proposed attention network's superiority over the existing state-of-the-art methods for multiclass lesion segmentation has been demonstrated by extensive experimental evaluations on the benchmark E-Ophtha and IDRiD fundus image datasets, by using the common evaluation metrics AUC, mAUC, Dice score and IoU.\\
\end{abstract}
\vspace{-2pt}



\section{\textcolor{IEEEblue1}{Introduction}}
\lettrine{\textbf{D}} iabetic retinopathy (DR) is the principal early indicator of diabetes mellitus, a pandemic condition that has affected a substantial segment of the global population at elevated risk for serious cardiovascular disorders. Addressing this issue is crucial, as diabetic retinopathy is a significant factor contributing to global blindness in recent years. The initiation of appropriate treatment to prevent irreversible vision loss is possible by the early diagnosis of DR through accurate fundus image analysis. The early warning signs are visually manifested in the form of multiple types of lesions such as soft exudates (SE), hard exudates (EX), hemorrhages (HE), and microaneurysms (MA) which can be automatically localized by observing few abnormal characteristics before the onset of actual vision impairment. Notably, the networks deploying deep representational learning are capable of efficiently evaluating a large cohort of fundus images in medical screenings, thus being useful in locations with restricted access to trained experts or clinicians.

The time-consuming and error-prone nature of manual evaluation in fundus images prompted the recent trend of automated multiclass lesion segmentation for the computer-aided DR diagnosis. Concurrently segmenting multiple classes of lesions to precisely demarcate their boundaries poses several challenges: (a) the shape, size and overall appearance of lesions within the same class may exhibit significant heterogeneity, (b) the accurate discrimination of different lesion types is hindered by their resemblance in appearances, (c) certain lesions, such as microaneurysms, are tiny and exhibit minimal contrast with the retinal background, (d) the frequency of few lesions is significantly lower than other lesions and such class imbalance makes effective model training a difficult task, (e) the retina's intricate background, which consists of blood vessels, optic disc, and other anatomical structures, can complicate the segmentation procedure. Furthermore, the lesion boundaries in fundus images are irregular and diffuse in nature in comparison to the sharply-contrasted boundaries found in case of natural objects. 

Convolutional neural networks (CNNs) have demonstrated exceptional performance in challenging segmentation tasks involving a wide array of imaging modalities over the past decade \cite{r1},\cite{r2}, \cite{r3},\cite{r4},\cite{r5},\cite{r16}.  Several single-class segmentation methods have been proposed in literature, each of which achieved satisfactory results by concentrating on a specific type of lesion in fundus images \cite{r6}, \cite{r7}, \cite{r8}, \cite{r9}, \cite{r10}. However, the difficulty to segregate all categories of lesions limits their diagnostic potential for early DR screening in the real hospital environment. Important contributions based on the specialized deep network designs have been reported in \cite{r11}, \cite{r12}, \cite{r13} involving different lesion classes of soft and hard exudates, hemorrhages, and microaneurysms. 

In contrast to designing specialized deep architectures, another interesting line of segmentation research has become effective where new add-on modules are integrated within the popular U-Net backbone \cite{r14}. The U-Net's modular and symmetric encoder-decoder structure with skip connections help in the localization of various anatomical structures. In this flexible approach, the innovative modules typically introduce additional mechanisms such as the residual learning, multi-scale processing and transformers to enhance its performance \cite{r17}, \cite{r18},\cite{r19}. A comprehensive summary of medical image segmentation models based on the U-Net is provided in the recent paper \cite{r15}. However, in our experiments, we have observed that the segmentation efficacy needs further improvement when the U-Net is applied in fundus images that contain complex multiple lesions in addition to its intricate background characteristics. Despite advancements in the segmentation of individual lesions categories, we observe that the potential of attention modeling has not been thoroughly explored for multiclass lesion segmentation in fundus images. Due to the fact that not every region of the retina carries equal importance for accurate segmentation of lesions, the deep network should concentrate only on the most informative retinal parts. This ensures that only lesion-relevant regions are highlighted while the irrelevant background and other anatomical structures get ignored. Therefore, it is crucial to design an advanced deep learning model that incorporates a lesion-aware attention mechanism to capture complex discriminative retinal features to address the challenges of multiclass lesion segmentation.

Our objective in this study is to formulate a novel attention mechanism based on the mathematical principles of Fisher information \cite{r32} and Wasserstein distance \cite{r33}.
Fisher information is a fundamental concept in information theory which is frequently employed in the fields of signal processing, machine learning and estimation theory. Fisher information has been incorporated in several important deep learning works such as \cite{r34}, \cite{r35}, \cite{r36}, \cite{r37}. Many pattern recognition problems have been solved using the linear discriminant analysis (LDA) \cite{r60} which is closely related to the Fisher information.
On the other hand, as a component of optimal transport theory, the Wasserstein distance is utilized in signal and image processing, as well as in deep learning. Several vital applications employ it for determining the distance between two probability distributions. For example, in Wasserstein GAN \cite{r38},
it is utilized to improve the stability of training compared to traditional GANs. It has been successfully applied for deep object detection \cite{r59} and alignment of distributions in unsupervised domain adaptation \cite{r39}. 

In this research, for the first time, we demonstrate that the attention weights in a CNN framework can be determined based on the combined knowledge of Fisher information and Wasserstein distance, which are at the heart of various important applications. In this specific context, the Fisher information assists in the identification of the salient feature space that carries the significant contributions from the lesion regions. The proposed attention module is named as the Fisher information-assisted Wesserstein attention mechanism (FIWAM) which distinguishes the salient and background feature spaces through optimal separability characteristics of the Fisher information matrix. The Wasserstein distance
acts as an effective metric for determining the separation of the feature distributions and it is employed to create a closed-form
expression for the attention weights. After integrating the FIWAM modules within U-Net backbone, the attention model's segmentation performance is improved as it could concentrate on the pertinent lesion regions through adaptive feature weighing process.

Below we summarize our main contributions:

\begin{itemize}

\item
In order to ensure that the salient features are most identifiable throughout the entire convolutional feature map, we determine the optimal threshold parameter that maximizes the Fisher information matrix. It is a tensor-wise adaptive separation procedure which is implemented by maximizing the cumulative sum of the Fisher information of salient and background feature spaces in a holistic manner.
  
  \item 
  The Wasserstein distance, that quantifies the degree of separability between the intrinsic feature distributions, is used to derive a closed-form expression for the attention weights. We rely on the symmetric choice of attention weights for salient and background feature spaces, that increases the Wasserstein distance by shifting the intrinsic distributions in opposing directions to generate the influenced feature distributions. Thus, the salient feature locations are more emphasized in lieu of suppressed background features as a consequence of this feature shifting effect.

\item
  The FIWAM modules are integrated within the U-Net backbone along the four skip connection paths in the encoder side. This enables the combination of the U-Net potential with the efficacy of proposed attention mechanism for selective focus on the complex lesions.
  Extensive experimental evaluations of the proposed model on benchmark E-Ophtha and IDRiD fundus image datasets demonstrate the superior performance for multiclass lesion segmentation.
  \end{itemize}

\section{\textcolor{IEEEblue1}{Related Work}}
\subsection{\textcolor{IEEEblue2}{Deep networks for multiclass lesion segmentation}}

The deep learning model, known as Progressive Multi-scale Consistent Network (PMCNet) for multiclass lesion segmentation in fundus images is proposed in \cite{r11}. It uses dynamic attention and progressively combines features from the adjacent layers to solve multi-scale feature learning and consistency issues. In \cite{r40}, the DS2F (Dual-Stream Shared Feature) architecture proposed a Shared Feature Extraction Module with a proxy task to enable the network concentrate on relevant features for enhanced lesion segmentation. In \cite{r12}, RILBP-YNet is proposed for accurately segmenting retinal lesions by combining the image and textural features extracted using the Local Binary Patterns. As shown in \cite{r17}, U-Net++ improves U-Net by adding stacked skip connections, which make it easier for features to spread across different scales. However, U-Net++ may need more computing resources due to these additional connections. Multiclass lesion segmentation can be improved with ResUnet, a combination of ResNet and U-Net \cite{r18}. ResNet prevents the vanishing gradient issue, allowing the model to learn more effective features.  In \cite{r19}, Att-UNet adds additive soft attention-based features to U-Net so that it can focus on the most important parts of the fundus image. 

DeepLabv3+ is a semantic segmentation model that integrates the advantages of encoder-decoder architectures and spatial pyramid pooling \cite{r1}. It extends the capabilities of DeepLabv3 by incorporating a decoder module to enhance segmentation results, particularly at the object boundaries. PSPNet introduces a pyramid pooling module to improve scene parsing performance by capturing the global context information at various scales, thereby providing a robust framework for pixel-level prediction \cite{r2}. The multiclass segmentation problem in fundus images can be resolved by CASENet, which is capable of accurately detecting category-aware semantic edges \cite{r50}. CASENet helps to accurately segment various regions in the fundus image by detecting the edges that correspond to different lesions. The HED model learns hierarchical representations that can help with the resolution of ambiguities in object boundary detection by utilizing fully convolutional networks with deep supervision \cite{r48}. The FCRN model is employed to segment exudates in fundus images by integrating multi-level hierarchical information to capture intricate patterns \cite{r49}. 
L-Seg is another important deep learning model that is specifically engineered to segment four distinct varieties of retinal lesions simultaneously. It employs a multi-channel bin loss and integrates the multi-scale feature fusion for lesion segmentation \cite{r51}.

\subsection{\textcolor{IEEEblue2}{Attention Mechanism}}
The deficiencies of CNNs in capturing long-range contextual dependencies are mitigated by using the visual attention mechanism. The attention modules in U-Net framework have shown to be advantageous for enhancing the network capabilities in applications such as liver, tumour and vessel segmentation \cite{r52}, \cite{r53}, \cite{r54}. The popular attention modules such as CBAM and Squeeze-and-excitation in a convolution feature-based  network separately employ the attention across the channel and spatial dimensions \cite{r42}, \cite{r43}. Whereas, the 3-D attention mechanism considers all three dimensions of the convolutional feature map to calculate attention coefficients throughout the entire tensor \cite{r41}. In many existing attention mechanisms that are designed within the convolutional framework, the computation of attention coefficients is found to be complex and manually crafted. 
Since the potential of attention modeling in segmentation of multiclass lesions in fundus images is limited, in this work, we design a novel attention mechanism based on the principles of Fisher information and Wasserstein distance, being conceptually simple and effective in performance.

\section{\textcolor{IEEEblue1}{Proposed Methodology}}
In this section, we first provide an overview of the proposed attention mechanism that utilizes the Fisher information to identify salient feature locations in the convolutional feature space and then detail each component of the proposed FIWAM attention module in the following subsections.
\subsection{\textcolor{IEEEblue2}{Fisher Information Measure}}
Fisher information (FI) is a fundamental concept in information theory that quantifies the amount of information that an observed sample of data provides about an unknown parameter in a statistical model \cite{r32}. A higher Fisher information measure suggests that the data contain a greater amount of information about the parameter, which in turn results in more precise and less uncertain parameter estimates. However, no attention mechanism in the framework of CNN has been formulated using FI to attain the state-of-the-art performance.

Given a probability distribution $p(x)$, the classical Fisher Information is defined as \cite{r32},
\begin{equation}
   I = \int \frac{(\frac{dp(x)}{dx})^{2}}{p(x)} dx.
\end{equation}

Given a convolutional feature map (tensor) that is associated with the discrete feature distribution such as a histogram with \textit{L} levels [0,1,..., \textit{L}], the number of elements or feature locations ($x_{i}$) with level \textit{i} is $n_{i}$ and the total number of elements is $N = n_{0} + n_{1} + n_{2}+.......+n_{L}$. The probability of the level \textit{i} is then defined as $p(x_{i}) = \frac{n_{i}}{N}, p(x_{i})\geq 0, \sum_{i = 0}^{L} p(x_{i}) = 1$. The Fisher information measure for the discrete case is then given by \cite{r32},
\begin{equation}
    FIM = \sum_{i = 0}^{i=L} \frac{(p(x_{i+1})-p(x_{i}))^2}{p(x_{i})}.
\end{equation}

\subsection{\textcolor{IEEEblue2}{Optimal separation of salient feature space using FI measure}}

Now, our objective is to determine the FIM based optimal parameter that can facilitate adaptive separation of salient discriminative features associated with the lesions from the irrelevant background. Indicating that the salient features are most identifiable at that threshold within the convolutional feature map, the optimal parameter is the one that maximizes the Fisher information. This adaptive separation procedure would prioritize the maximum separability of both categories of feature distributions, which is achieved by maximizing the cumulative sum of the Fisher information. Inspired by the concept of optimal thresholds in image processing research \cite{r44},\cite{r45}, our goal is to calculate the optimal threshold for the entire convolutional feature map in a holistic manner. The salient feature space is then composed of the feature elements greater than the parameter, while the background feature space is composed of those less than it. 

Let $M$ represents an intermediate convolutional feature map generated from the U-Net encoder with $C$ channels with the dimension $H \times W$. Let the background feature space is the set of elements with levels [0,$\frac{1}{K}$,$\frac{2}{K}$,...,\textit{t}] and the salient feature space is the set of elements with levels [\textit{t}+$\frac{1}{K}$,\textit{t}+$\frac{2}{K}$,...,1], where \textit{K} represents the number of bins which is chosen as 256. We will now determine the Fisher information measure for both parts of the convolutional feature space.

\begin{equation}
    FIM_{B}(t) = \frac{1}{Cp} \sum_{i = 0}^{i = t} \frac{(p(x_{i+1})-p(x_{i}))^2}{p(x_{i})}
\end{equation}
\begin{equation}
    FIM_{S}(t) = \frac{1}{1- Cp} \sum_{i = t+1}^{i = L} \frac{(p(x_{i+1})-p(x_{i}))^2}{p(x_{i})}
\end{equation}
where $Cp = \sum_{i = 0}^{t} p(x_{i})$ (cumulative probability of the background feature distribution) and \textit{t} is the threshold value.

We calculate the total \textit{FIM} as in the following\\
\begin{equation}
    FIM(t) = Cp*FIM_{B}(t) + (1-Cp)*FIM_{S}(t).
\end{equation}

Thus, the optimum threshold $t_{opt}$ that produces the best separation of salient and background feature spaces is given by,  
\begin{equation}
    t_{opt} =\arg\max_{t}(FIM(t))
\end{equation}
which is equivalent to 
\begin{equation}
    \triangleq \arg\min_{t}(\frac{(p(x_{t+1})-p(x_{t}))^2}{p(x_{t})})
\end{equation}
\begin{equation}
    S_{opt} = \{ z \in M \mid z \geq t_{opt} \}
\end{equation}
\begin{equation}
    B_{opt} = \{ z \in M \mid z < t_{opt} \}
\end{equation}
 where $S_{opt}$ and $B_{opt}$ represents the salient and background feature space, respectively.

Now, we create \textit{S} and \textit{B} which are the intrinsic salient and background feature distributions of the whole convolutional feature map by suitably converting $S_{opt}$ and $B_{opt}$ into the 1-D sequence of feature elements. In the next section, a novel attention weight formulation is derived to boost the salient feature locations while suppressing the background features by leveraging the Wasserstein distance metric.

\subsection{\textcolor{IEEEblue2}{Wasserstein distance}}
The proposed attention mechanism utilizes the Wasserstein distance between the salient and background feature distributions for calculating the attention weights. This facilitates the model's focus on discriminative multiclass lesions by effectively distinguishing between both feature spaces. A closed-form expression for the attention weights is found using the Wasserstein distance that serves as an important metric for assessing the degree of separability between two feature spaces. 

The Wasserstein distance, also referred to as the Earth Mover's Distance (EMD), quantifies the similarity or dissimilarity between two probability distributions that represent different regions in the context of image processing. A lower Wasserstein distance suggests that the distributions are more similar. So far, this important statistical concept has not been explored to create any kind of attention modeling in the CNN framework. 

The Wasserstein distance \textit{W} is a metric to describe the distance between two distributions \textit{p} and \textit{q}
is given by \cite{r33}:
\begin{equation}
    W = W(p,q) = \sqrt{\int_{0}^{1} | p^{-1}(u) - q^{-1}(u)|} 
\end{equation}
In this work, we specifically consider the squared Wasserstein distance:
\begin{equation}
\begin{split}
    d = \int_{0}^{1} | p^{-1}(u) - q^{-1}(u)| = (\mu_{p}-\mu_{q})^{2}+&(\sigma_{p}-\sigma_{q})^{2}+
    \\ &2\sigma_{p}\sigma_{q}(1 - \rho^{p,q})
\end{split}
\end{equation}
where, 
$\mu$ : represents the mean of the distribution\\
$\sigma$ : represents the standard deviation of the distribution\\
$\rho$ : represents the Pearson correlation between the two distributions.
\subsection{\textcolor{IEEEblue2}{Attention weight formulation using the Wasserstein distance}}

In the proposed model, we create an attention mechanism that takes the Wasserstein distance between the intrinsic salient and background feature distributions into account. The aim is to enhance the Wasserstein distance by shifting both intrinsic distributions, $S$ and $B$ respectively, in opposite directions to generate the influenced feature distributions. Due to this shifting effect, the salient features get enhanced against the backdrop of the suppressed background features. 

\begin{figure*}[t!]
  \centering
  \includegraphics[width=2.1\columnwidth]{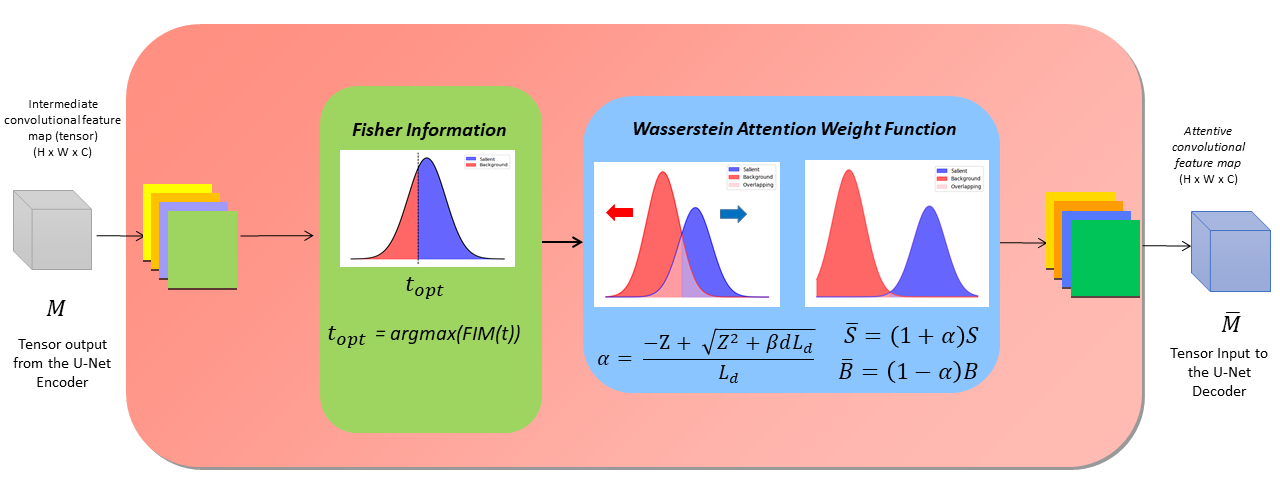}
  \caption{Overall block diagram of the proposed FIWAM attention module.}
\end{figure*}

In order to accomplish such effect, it is necessary to identify two attention based parameters. Let's assume that by multiplying the salient distribution with a factor of $\alpha_{s}$ and background distribution with $\alpha_{b}$, the Wasserstein distance is enhanced by the attention factor of $\beta$.
Let the Wasserstein distance between the two intrinsic distributions is given by
\begin{equation}
    d  = (\mu_{s}-\mu_{b})^{2}+(\sigma_{s}-\sigma_{b})^{2}+2\sigma_{s}\sigma_{b}(1 - \rho^{s,b})
\end{equation}
where \\
$\mu_{s}$ and $\mu_{b}$ : represent the mean of salient and background distributions respectively\\
$\sigma_{s}$ and $\sigma_{b}$ : represent the standard deviation of salient and background distributions respectively\\
$\rho^{s,b}$ : represents the Pearson correlation coefficient between the two distributions.
 
We particularly consider $\alpha_{s} = 1 + \alpha$ and $\alpha_{b} = 1-\alpha$ as the symmetric choice of attention weights for salient and background feature spaces that leads to the feature distribution shifting in opposite directions. Then, a closed-form expression for the value of $\alpha$ can be derived in terms of $\beta$ as follows. 

\begin{equation}
\begin{split}
    (1+\beta)d   &= ((1+\alpha)\mu_{s}-(1-\alpha)\mu_{b})^{2}+((1+\alpha)\sigma_{s}-\\
    &(1-\alpha)\sigma_{b})^{2}+2(1+\alpha)\sigma_{s}(1-\alpha)\sigma_{b}(1 - \rho^{s,b})
\end{split}
\end{equation}
Although the mean and standard deviation of the feature distribution are altered after being multiplied by a factor, the correlation coefficient between the distributions remains unaffected. By simplifying further, we obtain a quadratic equation in terms of $\alpha$ :\\
\begin{equation}
\begin{split}
    \alpha^{2}[(\mu_{s}+\mu_{b})^{2}+&(\sigma_{s}+\sigma_{b})^{2}-2\sigma_{s}\sigma{b}(1-\rho^{s,b})] \\
    &+ 2\alpha[(\mu_{s}^{2}-\mu_{b}^{2})+(\sigma_{s}^{2}-\sigma_{b}^{2})] - \beta d = 0
\end{split}
\end{equation}

Thus,
\begin{equation}
    \alpha = \frac{-Z + \sqrt{Z^{2}+\beta dL_{d}}}{L_{d}}
\end{equation}

where
$Z = (\mu_{s}^{2}-\mu_{b}^{2})+(\sigma_{s}^{2}-\sigma_{b}^{2})$\\
 and $L_{d} = (\mu_{s}+\mu_{b})^{2}+(\sigma_{s}+\sigma_{b})^{2}-2\sigma_{s}\sigma_{b}(1 - \rho^{s,b})$.\\

We could not pursue the other solution for $\alpha$ by using the negative sign while solving the quadratic equation (Eq. 14), since it will lead to the undesirable behavior of suppressing the salient feature space and
enhancing the background.
The attention weights $\alpha_{s}$ and $\alpha_{b}$ are then found as $\alpha_{s} = 1+\alpha$ and $\alpha_{b} = 1-\alpha$. The influenced feature spaces are obtained as \\

\begin{equation}
    \overline{S}_{opt} = (\alpha_{s})S_{opt}
\end{equation}

\begin{equation}
    \overline{B}_{opt} = (\alpha_{b})B_{opt}.
\end{equation}

With proper combination of the influenced feature spaces, $\overline{S}_{opt}$ and $\overline{B}_{opt}$, we generate the attentive convolutional feature map

\begin{equation}
\overline{M}=\overline{S}_{opt}\cup\overline{B}_{opt}.
\end{equation}

\subsection{\textcolor{IEEEblue2}{Complete Model Architecture}}

In this work, we consider the U-Net architecture as the backbone where different numbers of filters [16, 32, 64, 128, 256] are chosen in four different levels. Here, the numbers of filters are intentionally selected to be significantly lower than the standard U-net choice in order to reduce the complexity of implementation. The proposed model comprises approximately 1.95 million parameters, in contrast to the original U-Net architecture \cite{r14}, which contains 31 million parameters. The newly designed FIWAM attention modules are integrated along the four skip connection paths between the encoder and decoder blocks. The overall architecture of the FIWAM-integrated deep attention network is given in \textcolor{IEEEblue3}{Fig. 2}.
When the U-Net is integrated with FIWAM attention modules, it results in a model that can more effectively focus on the important lesions while performing pixel-wise segmentation without increasing the trainable parameters. By exploiting the proposed attention mechanism, the deep network can enhance its ability to capture discriminative regions and fine features by dynamically adjusting the relevance of different feature elements. When the proposed attention module is incorporated to the base architecture, it doesn't increase the network's trainable parameters which is evident from the computation steps of Fisher information-based optimal threshold parameter and Wasserstein distance-based attention weights. It also results in delineating the challenging multiclass lesions with a fast inference time. The attention-based segmentation method that has been proposed is advantageous for systems that are equipped with a fundus imaging camera, as it helps in the complete automation of medical diagnosis for diabetic retinopathy.
 
\begin{figure*}[t!]
  \centering
  \includegraphics[width=2.0\columnwidth]{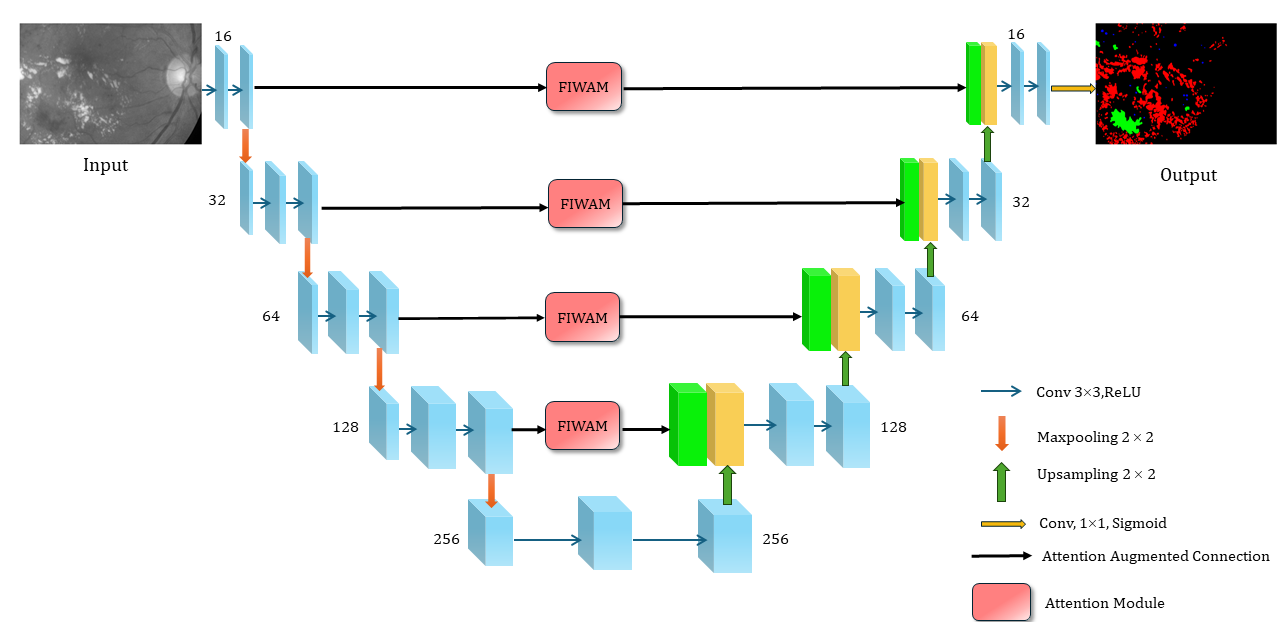}
  \caption{Complete architecture of the proposed FIWAM-integrated deep attention network.}
\end{figure*}

\subsection{\textcolor{IEEEblue2}{Effect of proposed attention in fundus images}}
To observe the working of the proposed attention mechanism, a fundus image shown in \textbf{\textcolor{IEEEblue3}{Fig. 3}} is given as test input to the encoder side (after training up to 30 epochs). Two intermediate convolutional feature maps are randomly extracted out of 32 channels from the second level of the encoder block. These two feature maps are supplied as input to the FIWAM module. Due to the application of the proposed attention mechanism on both feature maps, it is  observed that a lot of irrelevant information such as the optic disc and nerves are suppressed and the lesions are enhanced as shown in \textbf{\textcolor{IEEEblue3}{Fig. 4}}. Here the value $\beta$ is set to 0.2 which means the Wasserstein distance will get increased by 20\%.
\vspace{10pt}
\begin{figure}[ht]
  \centering
  \includegraphics[width=0.8\columnwidth]{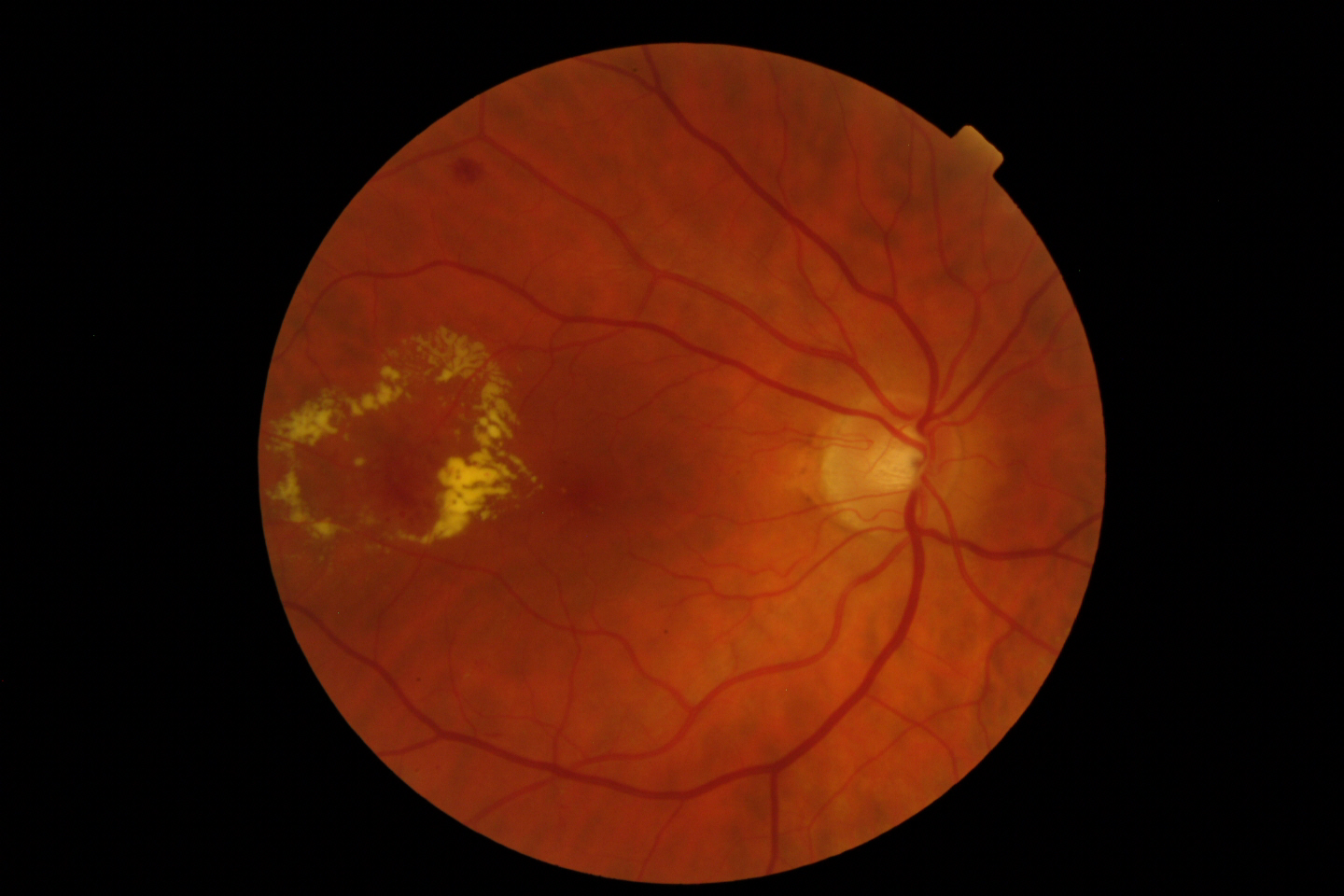}
  \caption{Sample image taken from the E-Ophtha dataset for illustrating the working principle of the proposed attention mechanism.}
\end{figure}

\begin{figure}[ht]
  \centering
    \subfigure[]
     {\includegraphics[width=0.5\textwidth]{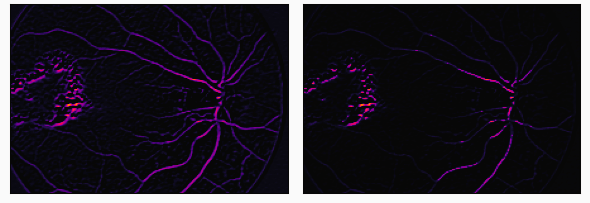}}
    \subfigure[]
    {\includegraphics[width=0.5\textwidth]{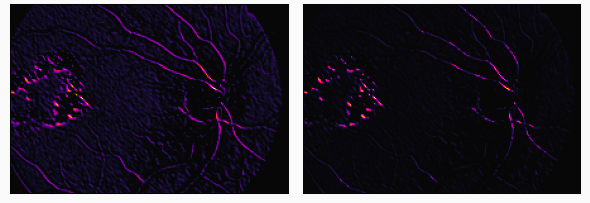}}
  \caption{The effect of FIWAM module on two feature maps extracted from the 32-channel tensor in the second level of the encoder. The left image indicates the original feature map and the right image illustrates the effect of proposed attention on it, in both cases.}
\end{figure}

\newpage
\subsection{\textcolor{IEEEblue2}{Effect of feature shifting}}
For all the extracted 32 feature maps (second level of the encoder), the salient and background feature space is separated by applying the optimum threshold estimation described in FIWAM. In \textbf{\textcolor{IEEEblue3}{Fig. 5}}, the initial Wasserstein distance between the salient and background feature distributions is measured as 0.0073. By applying the Eq. 15 for different values of $\beta$ as 0.5, 0.9, and 1.2, we calculate the corresponding attention weights $\alpha_{s}$ and $\alpha_{b}$. These weights modify the Wasserstein distance to increase to (1+$\beta$) times the original value, as mentioned in the figures. Consequently, the new distances become 0.1095 (1 + 0.5 times the original), 0.13875 (1 + 0.9 times the original), and 0.1606 (1 + 1.2 times the original) for $\beta$ values of 0.5, 0.9, and 1.2, respectively.

\begin{figure}[ht]
  \centering
    \subfigure[before attention]{\includegraphics[width=0.21\textwidth]{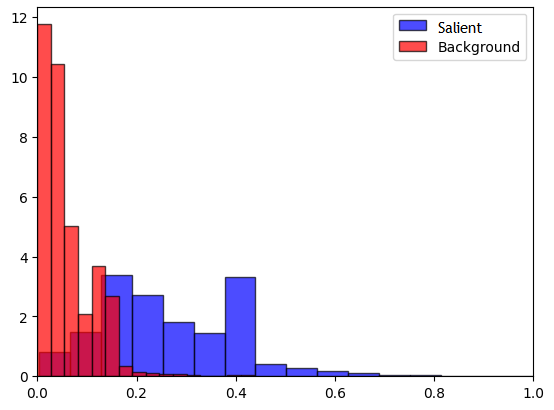}}
    \subfigure[after attention ($\beta$=0.5)]{\includegraphics[width=0.21\textwidth]{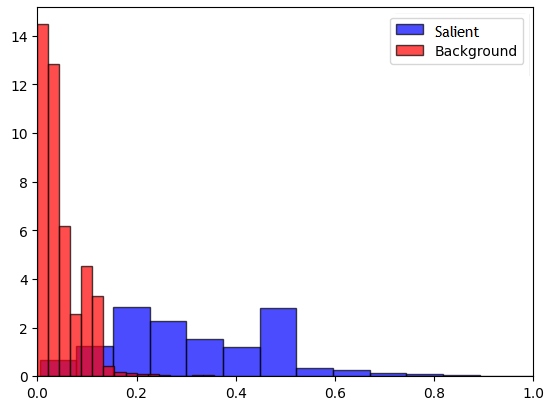}}
    \subfigure[after attention ($\beta$=0.9)]{\includegraphics[width=0.21\textwidth]{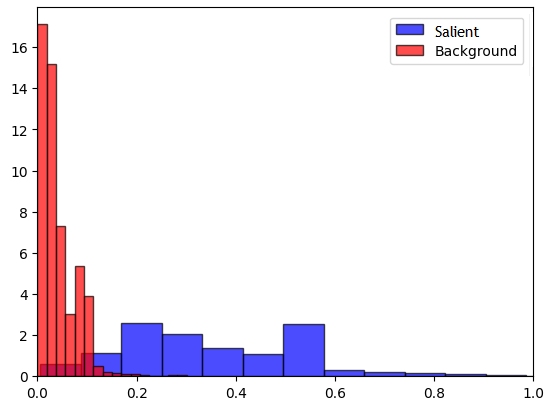}}
    \subfigure[after attention ($\beta$=1.2)]{\includegraphics[width=0.21\textwidth]{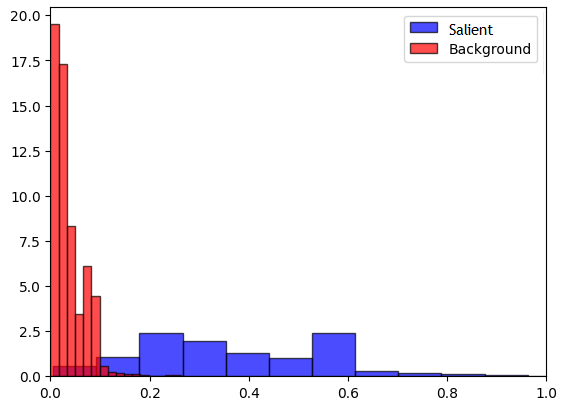}}
  \caption{The effect of attention weight on histogram distributions of the salient and background feature space, with 32-channel feature map from the second level of the encoder, for $\beta = 0.5, 0.9$ and $1.2$.}
\end{figure}

\begin{figure}[ht]
  \centering
    \subfigure[before attention]{\includegraphics[width=0.21\textwidth]{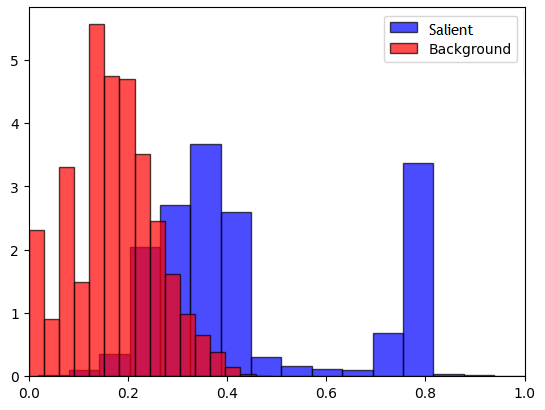}}
    \subfigure[after attention ($\beta$=0.5) ]{\includegraphics[width=0.21\textwidth]{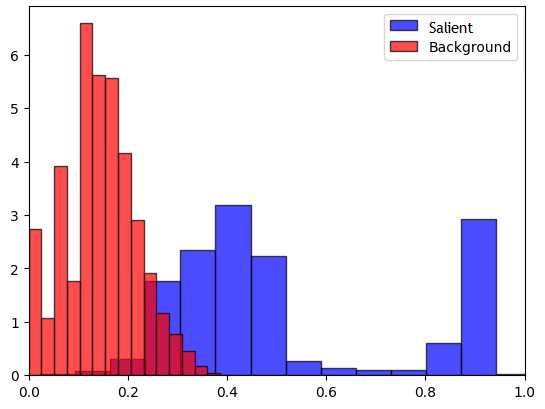}}
    \subfigure[after attention ($\beta$=0.9)]{\includegraphics[width=0.21\textwidth]{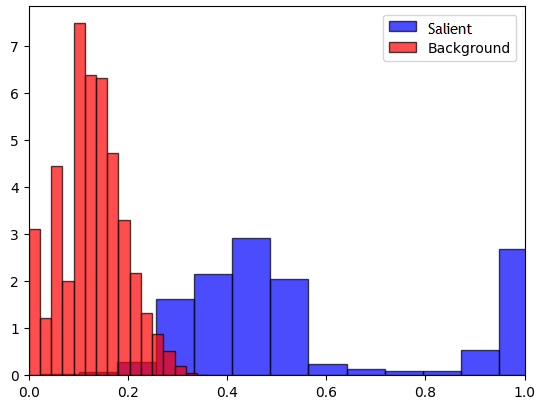}}
    \subfigure[after attention ($\beta$=1.2)]{\includegraphics[width=0.21\textwidth]{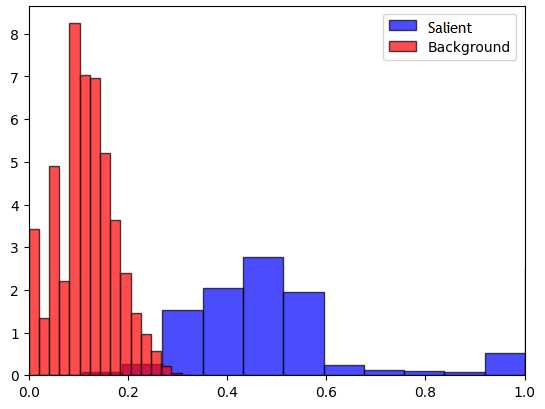}}
  \caption{The effect of attention weight on histogram distributions of the salient and background feature space, with 16-channel feature map from the first level of the encoder, for $\beta = 0.5, 0.9$ and $1.2$.}
\end{figure}

In \textbf{\textcolor{IEEEblue3}{Fig. 6}}, we similarly examine the salient and background feature distribution shift effects with 16 feature maps, collected from the first level of the encoder. The initial Wasserstein distance here is 0.1468. As before, we find that the modified Wasserstein distance will be (1+$\beta$) times the original distance for each case. Additionally, we visually assess the impact of the attention weights which illustrate that both feature distributions indeed shift in the opposite directions.

\subsection{\textcolor{IEEEblue2}{Visualization of Attention Maps}}

The Grad-CAM technique \cite{r61} is utilized to create class activation maps on the sample image patche from the E-Ophtha dataset which are displayed in \textcolor{IEEEblue3}{Fig 7}. In relation to the lesion ground truth, it contrasts the regions that our proposed FIWAM model and the backbone U-Net actually focus on during the training process. The regions with most attention are indicated in yellow color. The more effective feature selection capabilities of the FIWAM as compared to the standard U-Net, which actually focuses on the crucial regions while substantially suppressing the background, is visually confirmed by the class activation maps.
\begin{figure}[ht]
  \centering
    \subfigure[]
    {\includegraphics[width=0.16\textwidth]{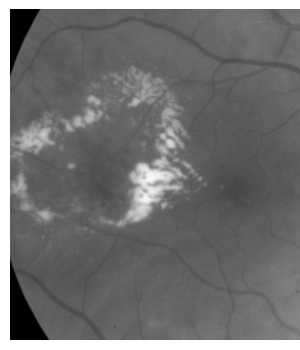}}
    \subfigure[]
    {\includegraphics[width=0.16\textwidth]{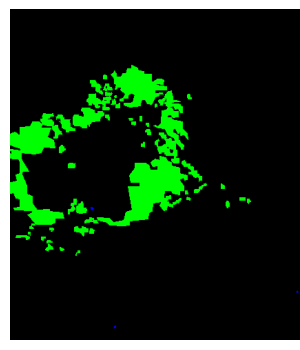}}
    \subfigure[]
    {\includegraphics[width=0.16\textwidth]{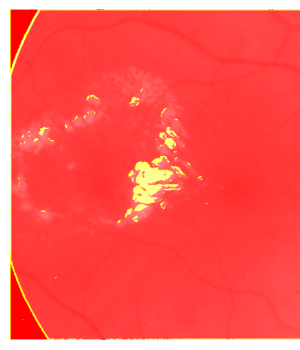}}
    \subfigure[]
    {\includegraphics[width=0.16\textwidth]{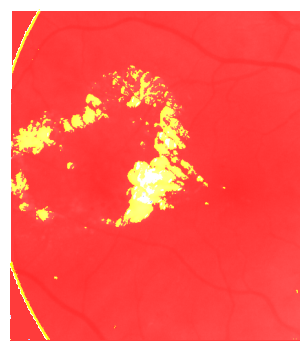}}
  \caption{(a) Input patch image taken from the E-Ophtha dataset, (b) ground truth, (c) attention map obtained by only using the backbone U-Net, (d) attention map obtained by using the FIWAM-integrated attention network.}
\end{figure}
\subsection{\textcolor{IEEEblue2}{Loss Function}}
In our experiments, the training process was conducted using the categorical cross entropy loss function. 
\begin{equation}
    CCE_{y,\hat{y}} = -\sum_{j = 1}^{k} y_{j} log(\hat{y_{j}})
\end{equation}
where $y$, $\hat{y}$, $k$ are ground truth, predicted lesion maps
of the input fundus images, and the number of lesion types,
respectively.

\section{\textcolor{IEEEblue1}{EXPERIMENTS}}
In this section, we introduce the datasets used for multiclass lesion segmentation, evaluation metrics, implementation details and explain the experiments conducted to show the effectiveness of our proposed attention module. 
\subsection{\textcolor{IEEEblue2}{Datasets}}
\subsubsection{\textcolor{IEEEblue2}{E-Ophtha Dataset}}
The E-Ophtha dataset \cite{r46} is composed by two parts: E-Ophtha EX and E-Ophtha MA. Each part contains the pixel-level lesion annotation; the E-Ophtha-MA dataset contains 148 images with MA, and the E-Ophtha-EX dataset contains 47 images with exudates. Considering the multiclass lesion segmentation task, we have selected a total of 18 images that contained all the lesion class annotations from this dataset. In this experiment, we have used 10 fundus images for training and the remaining 8 images for testing. 

\subsubsection{\textcolor{IEEEblue2}{IDRiD Dataset}}
This dataset includes 81 images with a resolution of 2848×4288, along with the pixel-level annotations for EX, HE, MA, and SE  \cite{r47}. Each image may contain multiple lesion labels. The dataset is officially split into a training set of 54 images and a test set of 27 images.
\subsection{\textcolor{IEEEblue2}{Evaluation Metrics}}
For the sake of fair comparison, the results are provided by following the experimental protocol and common evaluation metrics such as AUC, mAUC, Dice score and IoU used in the state-of-the-art multiclass lesion segmentation methods reported in \cite{r11}, \cite{r51}.
We utilized the area under the curve (AUC) of the precision-recall curve to assess the performance of our proposed method. The mean AUC (mAUC) was then employed to get the overall effectiveness across various types of lesions in a multiclass segmentation framework. Additionally, to enhance the performance evaluation, we incorporated the IoU and Dice score as other evaluation metrics.

\subsection{\textcolor{IEEEblue2}{Data Preparation}}
In our experiments, a patch-based training strategy was implemented to handle the large input image size. The original images underwent resizing and data augmentation (random cropping, horizontal and vertical flipping) to enhance the data diversity. The patches of size 480x720 were extracted from the E-Ophtha and IDRiD dataset images. Ground truth masks were correspondingly generated in a patch-wise manner by incorporating multiple lesion classes so that the target conditions are accurately represented.

\subsection{\textcolor{IEEEblue2}{Implementation details}}
To measure and observe the effectiveness of our proposed attention network, we have compared with the baseline U-Net architecture \cite{r14}, ResUNet \cite{r18} and other attention integrated U-Net models such as SimAM \cite{r41}, CBAM \cite{r42}, SE \cite{r43}, Att-UNet \cite{r19}. 
We implemented these models such that their backbone also contain the same number of filters in four levels as in the proposed model. We have manually adjusted the hyperparameters of all the models to yield best performances for a fair comparison. The models are trained on the E-Ophtha and IDRiD datasets for 70 epochs using the Adam optimizer with a learning rate of 0.0001 and CCE loss. The model performance is rigorously assessed using AUC, mAUC, Dice coefficient, and IoU metrics. 

All the model configurations are trained 
using the Keras framework and Tensorflow 2.10, on a single
GPU computer with 12 GB RAM and Quadro P4000 GPU. For inference, each image patch takes 145
ms while the complete test image consumes 982 ms approx. on average.
The code with tensorflow based python implementation of the
proposed model will be made available in the following link \cite{r62}.

\subsection{\textcolor{IEEEblue2}{Ablation and Comparison studies}}
To understand the working of the proposed attention mechanism, ablation studies are carried out by varying the attention factor $\beta$ and the number of FIWAM modules placed within the skip connection paths between the encoder and decoder blocks. \textcolor{IEEEblue3}{Table I} demonstrates a clear correlation between the number of FIWAM modules and segmentation performance on the E-Ophtha dataset. As the number of attention modules increases from 1 to 4, there is a consistent improvement in terms of all the evaluation metrics. This indicates that incorporating more number of attention modules enhances the model's ability to extract relevant discriminative features, leading to improved segmentation performance. Therefore, using the attention modules in all four skip connections appears to be the optimal configuration for the proposed model based on the experimental results.

\begin{table}[h!]
				\centering\renewcommand{\arraystretch}{1.3}
                \caption{\textcolor{IEEEblue}{Ablation study shows the AUC of each classes EX, MA with mAUC, Dice and IoU scores with different number of FIWAM modules for E-Ophtha Dataset}}
				\begin{tabular}{| c | c | c | c| c| c|}
					\hline
					\textbf{Modules} & \textbf{EX} & \textbf{MA} & \textbf{mAUC} & \textbf{Dice} & \textbf{IoU} \\
					\hline
					1& 0.6359 & 0.3729 & 0.5044  & 0.3327 & 0.2196 \\
					2 & 0.6547 & 0.3687 & 0.5117 & 0.3477& 0.2242 \\
					3 & 0.6989 & 0.3993 & 0.5491 & 0.4353 & 0.3046 \\
                         4 & 0.7611 & 0.4212 & \textbf{0.5911} & \textbf{0.4732} & \textbf{0.3581} \\
					\hline
				\end{tabular}

    \end{table}

\begin{table}[h!]
				\centering\renewcommand{\arraystretch}{1.3}
                \caption{\textcolor{IEEEblue}{Ablation study shows the AUC of each classes EX, MA with mAUC, Dice and IoU scores by varying the attention factor $\beta$ for E-Ophtha Dataset}}
				\begin{tabular}{| c | c | c | c| c| c|}
					\hline
					\textbf{$\beta$} & \textbf{EX} & \textbf{MA} & \textbf{mAUC} & \textbf{Dice} & \textbf{IoU} \\
					\hline
					0.2& 0.4592 & 0.3081 & 0.3836  & 0.1481 & 0.1253 \\
					0.4 & 0.6726 & 0.3041 & 0.4884 & 0.4396& 0.3022 \\
					0.6 & 0.6825 & 0.3878 & 0.5352 & 0.4449 & 0.3153 \\
                         0.8 & 0.6531 & 0.3728 & 0.5129 & 0.3693 & 0.2602 \\
                         1.0 & 0.7022 & 0.3938 & 0.5479 & 0.4461 & 0.3163 \\
                        1.2 & 0.7611 & 0.4212 & \textbf{0.5911} & \textbf{0.4732} & \textbf{0.3581} \\
                        1.4 & 0.4797 & 0.2898 & 0.3847 & 0.1812 & 0.1261 \\
					\hline
				\end{tabular}
    \end{table}
\begin{figure*}[ht!]
  \centering
    {\includegraphics[width=0.27\textwidth]{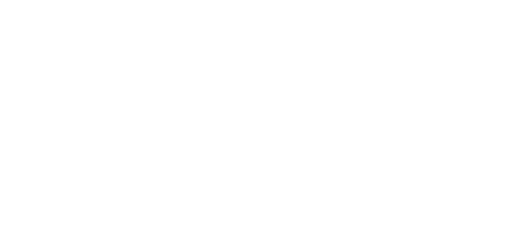}}
    \subfigure[Input image]
    {\includegraphics[width=0.27\textwidth]{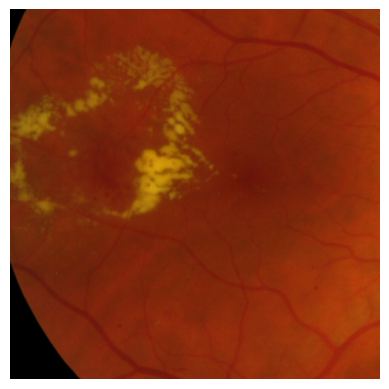}}
    {\includegraphics[width=0.27\textwidth]{white.png}}
    \subfigure[Ground Truth]
    {\includegraphics[width=0.27\textwidth]{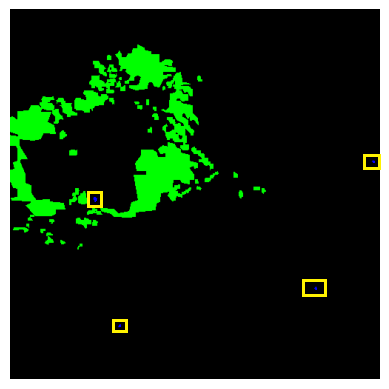}}
     \subfigure[U-Net]
    {\includegraphics[width=0.27\textwidth]{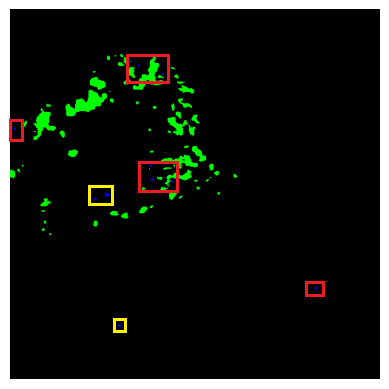}}
    \subfigure[ResUnet]
    {\includegraphics[width=0.27\textwidth]{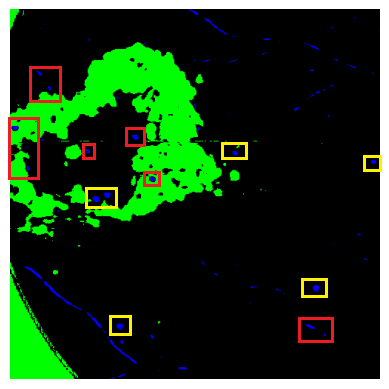}}
    \subfigure[U-Net+SimAM]
    {\includegraphics[width=0.27\textwidth]{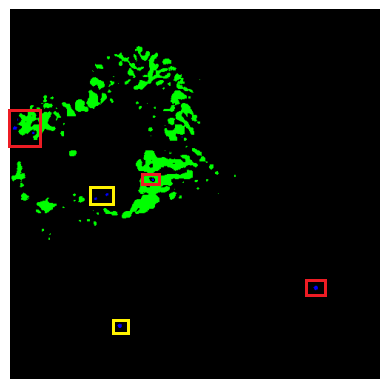}}
    \subfigure[PMCNet]
    {\includegraphics[width=0.27\textwidth]{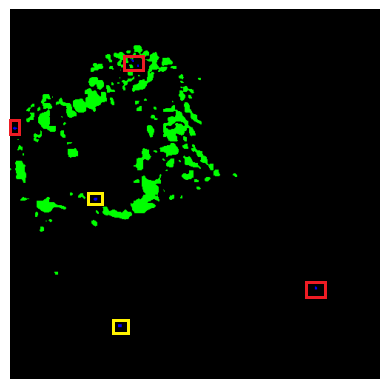}}
    \subfigure[Proposed model]
    {\includegraphics[width=0.27\textwidth]{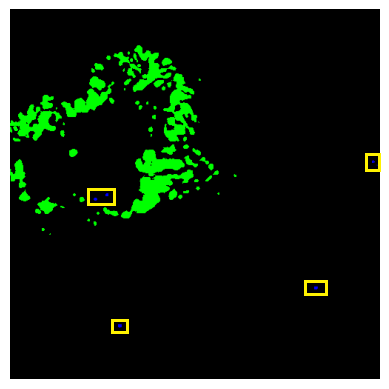}}
  \caption{(a) A test input fundus image taken from the E-Ophtha dataset, its ground truth is shown in (b), the predicted segmentation outputs are shown for different models, (c) U-net, (d) ResUnet, (e) U-Net+SimAM, (f) PMCNet, (g) Proposed model. Green and Blue markings denote EX and MA respectively, best viewed in color and with zoom factor. MA lesions are highlighted with yellow boxes and false positives are highlighted with red boxes.}
\end{figure*}

\begin{table*}[ht!]
				\centering\renewcommand{\arraystretch}{1.3}
                \caption{\textcolor{IEEEblue}{
                Performance comparison of various multiclass segmentation methodologies on E-Ophtha dataset}}
				\begin{tabular}{| c | c | c | c| c| c|}
					\hline
					\textbf{Models} & \textbf{EX} & \textbf{MA} & \textbf{mAUC} & \textbf{Dice} & \textbf{IoU} \\
					\hline
					\textbf{U-Net \cite{r14}}& 0.5510 & 0.4058 & 0.4784 & 0.3133 & 0.1896\\
					\textbf{ResUNet \cite{r18}} & 0.4567 & 0.1861 & 0.3214 & 0.0121 & 0.0061 \\
                        \textbf{Att-UNet \cite{r19}} & 0.4894 & 0.1716 & 0.3305 & 0.2614 & 0.1571 \\
					\textbf{U-Net + SimAM \cite{r41}} & 0.6655 & 0.3809 & 0.5232 & 0.4057 & 0.2746 \\
                         \textbf{U-Net + CBAM \cite{r42}} & 0.6763 & 0.3436 & 0.5100 & 0.3975 & 0.2714 \\
                        \textbf{U-Net + SE \cite{r43}} & 0.6794 & 0.3704 &  0.5249 & 0.4077  & 0.2778 \\
					\hline
                        \textbf{L-Seg \cite{r51}} & 0.4171 & 0.1687 & 0.2929 & - & - \\
                        \textbf{PSPNet \cite{r2}} & 0.2903 & 0.1021 & 0.1962 & 0.1483 & 0.1163 \\
                        \textbf{CASENet \cite{r50}} & 0.1715 & 0.1565 & 0.1640 & - & - \\
                        \textbf{HED \cite{r48}} & 0.1345 & 0.0639 & 0.0992 & - & - \\
                        \textbf{FCRN \cite{r49}} & 0.1675 & 0.0269 & 0.0972 & - & - \\
                        \textbf{RILBP-YNet \cite{r12}} & 0.5147 & 0.2092& 0.3399 & - & - \\
                        \textbf{Trans2U-Net \cite{r13}} & 0.6924 & 0.4062 & 0.5493 & - & - \\
                        \textbf{DeepLabv3+ \cite{r1}} & 0.5324 & 0.0465 & 0.2895 & 0.2932 & 0.2167 \\
                        \textbf{PMCNet \cite{r11}} & 0.5120 & 0.3060 & 0.4090 & 0.4543 & 0.3070 \\
                        \textbf{Proposed model} & 0.7611 & 0.4212 & \textbf{0.5911} & \textbf{0.4732} & \textbf{0.3581} \\
					\hline
				\end{tabular}
                 \hspace{20mm}
				
    \end{table*}
\textcolor{IEEEblue3}{Table II} demonstrates the impact of the attention factor ($\beta$) on the performance of the proposed model for the E-Ophtha dataset. We observe that for the specific $\beta$ value of 1.2, the model yields the best results in terms of AUC, mAUC, Dice, and IoU as compared to the other cases.
The optimal performance is achieved with $\beta$ = 1.2, suggesting that this particular value effectively captures the contribution of attentive features to the model's decision-making process. However, it's crucial to note that values within the range of 0.4 to 1.0 also provide competitive results, indicating a certain degree of robustness to the parameter tuning process.

Along with the attention integrated models, we have also compared with other specialized  SOTA models that were applied for multiclass segmentation in fundus images such as L-Seg \cite{r51}, RILBP-YNet \cite{r12}, DeepLabv3+ \cite{r1}, CASENET \cite{r50}, HED \cite{r48}, FCRN \cite{r49}, Trans2U-Net \cite{r13}, DS2F \cite{r40} and PMCNet \cite{r11}. For accurate comparison with these models, we have considered their best reported performances available for both datasets.
\textcolor{IEEEblue3}{Table III} provides a comparative analysis of all the models that have been implemented on the E-Ophtha dataset. Based on the performance metrics, we have observed that our proposed model outperforms the existing methods on this dataset.

The U-Net serves as the baseline for this analysis for performance evaluation. While U-Net provides a solid foundation, its performance reduces due to its limited ability in effectively capturing complex relationships within the fundus image.
To address this limitation, several attention mechanisms, including SimAM, CBAM, and SE, have been integrated within the U-Net architecture. These methods also enhance the model's ability to focus on relevant features by assigning adaptive weights to different parts of the input. While these attention-based variants demonstrate improved performances over the baseline U-Net, they still exhibit limitations in accurately capturing the intricacies of the challenging multiclass segmentation task. In contrast, the proposed method outperforms all other attention-based variants on the E-Optha dataset.

\textcolor{IEEEblue3}{Fig 8} provides a detailed qualitative comparison of our proposed model against other methods, including U-Net, ResUnet, U-Net+SimAM attention, and PMCNet, by using a test image from the E-Ophtha dataset. In the ground truth, the green and blue annotations represent the hard exudates and microaneurysm lesions, respectively. The baseline U-Net model struggles with the accurate segmentation of hard exudates, leading to a low true positive rate, as seen in (\textcolor{IEEEblue3}{Fig 8c}). Conversely, our method shows a marked improvement in EX segmentation, with a notable increase in the true positive detections, as illustrated in (\textcolor{IEEEblue3}{Fig 8g}). 
Given the small size of MA lesions, they are highlighted with a yellow box in the ground truth. The baseline U-Net fails to segment MA lesions correctly, resulting in more false positives. Additionally, the U-Net model mistakenly predicts many MA lesions that are actually EX lesions, indicated by red boxes. The ResUnet model also struggles with MA lesions, as shown in \textcolor{IEEEblue3}{Fig 8d}. 
The application of SimAM attention in the U-Net \textcolor{IEEEblue3}{Fig 8e} improves the performance by reducing the number of false positives for MA class. A similar enhancement is observed in the PMCNet predictions (\textcolor{IEEEblue3}{Fig 8f}.). However, our proposed model (\textcolor{IEEEblue3}{Fig 8g}.) achieves the best output by substantially increasing the true positives for both EX and MA classes, while eliminating false positives in the MA class, closely aligning with the  ground truth predictions. Our model also addresses the challenges of accurately segmenting MA lesions with low false positives, while reducing the erroneous segmentation of EX lesions, resulting in a more precise segmentation output.

This superior performance is attributed to the innovative techniques employed in the proposed FIWAM module. By leveraging Fisher information to determine an optimal parameter that separates the salient lesion parts from the background, the proposed attention mechanism effectively highlights the regions of interest. Furthermore, the attention weight function, derived from the Wasserstein distance in a closed-form expression, enhances the representation of lesion parts while suppressing the unnecessary background information. This combined approach enables us to extract discriminative features and effectively captures contextual relationships within the fundus image, leading to its superior performance across all evaluation metrics as the state-of-the-art method for the E-Ophtha dataset.

\textcolor{IEEEblue3}{Table IV} presents a comparative analysis of different models applied to the more challenging IDRiD dataset, which encompasses four lesion classes: hard exudates (EX), hemorrhages (HE), microaneurysms (MA), and soft exudates (SE). Unlike the E-Ophtha dataset, the IDRiD dataset presents more complex scenarios due to the increased number of lesion classes and their varying appearances. The proposed model demonstrates consistent superiority over the baseline U-Net, its attention-based variants and other dedicated models on the IDRiD dataset as well. This highlights the robustness and generalizability of our approach in effectively handling multiclass lesion segmentation task in challenging situations. The proposed method’s ability to accurately discriminate between different lesion types while suppressing the background noise is crucial for achieving high performance on both datasets.
\begin{figure*}[ht!]
  \centering
    {\includegraphics[width=0.32\textwidth]{white.png}}
    \subfigure[Input image]
    {\includegraphics[width=0.32\textwidth]{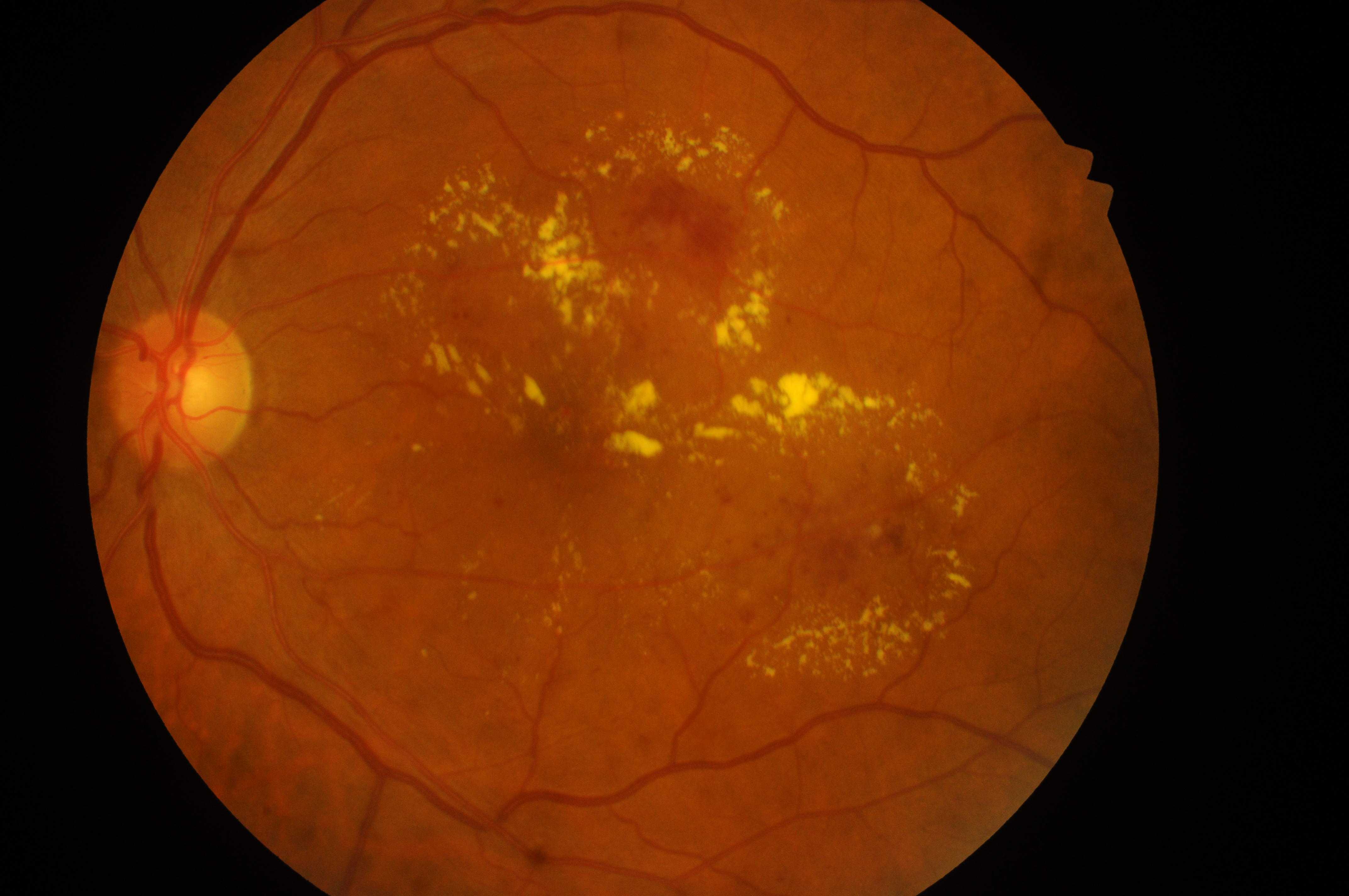}}
    {\includegraphics[width=0.32\textwidth]{white.png}}
    \subfigure[Ground Truth]
    {\includegraphics[width=0.32\textwidth]{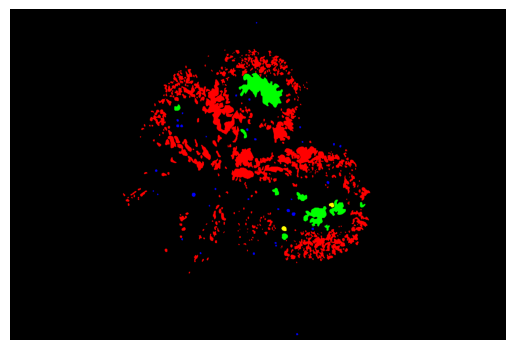}}
    \subfigure[U-Net]
    {\includegraphics[width=0.32\textwidth]{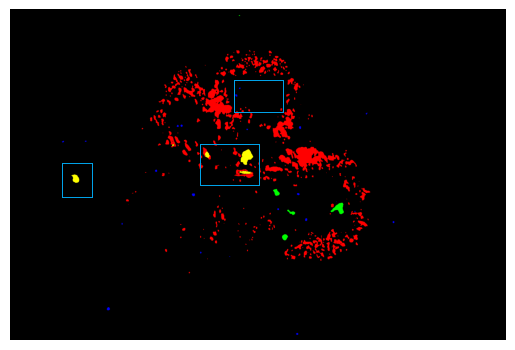}}
    \subfigure[ResUnet]
    {\includegraphics[width=0.32\textwidth]{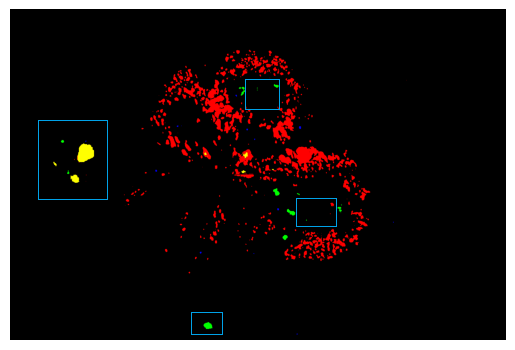}}
    \subfigure[U-Net + SimAM]
    {\includegraphics[width=0.32\textwidth]{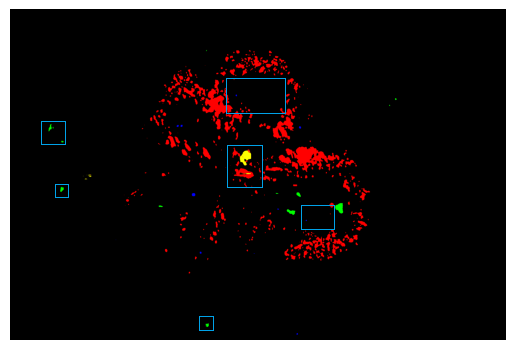}}
    \subfigure[PMCNet]
    {\includegraphics[width=0.32\textwidth]{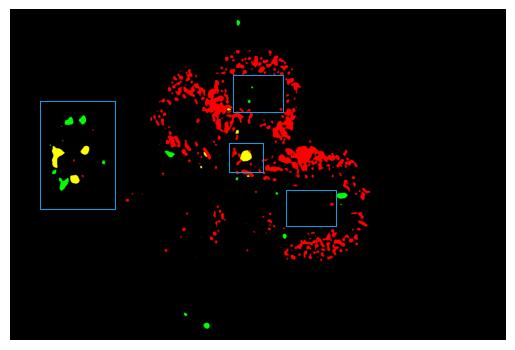}}
    \subfigure[Proposed model]
    {\includegraphics[width=0.32\textwidth]{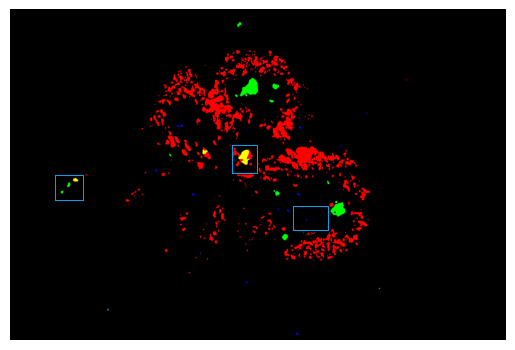}}
  \caption{(a) A test input fundus image taken from the IDRiD dataset, its ground truth is shown in (b), the predicted segmentation outputs are shown for different models, (c) U-Net, (d) ResUnet, (e) U-Net+SimAM, (f) PMCNet, (g) Proposed model. Red, green, blue, and yellow markings denote EX, HE, MA, and SE, respectively. (best viewed in color and with zoom factor)}
\end{figure*}

\textcolor{IEEEblue3}{Fig 9} presents a qualitative comparison of our proposed attention mechanism against other models using a test image from the IDRiD dataset. The ground truth (\textcolor{IEEEblue3}{Fig 9b}) identifies four distinct lesion classes: Hard Exudates (EX, red), Hemorrhages (HE, green), Microaneurysms (MA, blue), and Soft Exudates (SE, yellow). The baseline U-Net model (\textcolor{IEEEblue3}{Fig 9c}) struggles with accurate segmentation across all lesion classes, resulting in low true positive rates.
In contrast, our proposed model shows a substantial improvement in the segmentation performance, with a more accurate segmentation map (\textcolor{IEEEblue3}{Fig 9g}).

Although the ResUnet model (\textcolor{IEEEblue3}{Fig 9d}) and the PMCNet (\textcolor{IEEEblue3}{Fig 9f}) demonstrate promising results, they still suffer from a considerable number of false positives, particularly in the SE class.
The integration of the SimAM attention module (\textcolor{IEEEblue3}{Fig 9e}) leads to a more refined segmentation map, with improved localization of lesion boundaries. A similar improvement is observed in the predictions made by PMCNet (\textcolor{IEEEblue3}{Fig 9f}). However, our proposed model (\textcolor{IEEEblue3}{Fig 9g}) significantly performs better than the other methods in terms of segmentation output quality. This is particularly evident in the increased true positive rates for the MA class and the marked reduction in false positives for SE and other lesion types. The superior performance of our model in distinguishing between different lesion classes while suppressing the background noise is crucial for achieving high performance on complex dataset images like IDRiD.

\begin{table*}[ht!]
				\centering\renewcommand{\arraystretch}{1.3}
                \caption{\textcolor{IEEEblue}{
                Performance comparison of various multiclass segmentation methodologies on IDRiD dataset.}}
				\begin{tabular}{| c | c | c | c| c| c| c| c|}
					\hline
					\textbf{Models} & \textbf{EX} & \textbf{HE} & \textbf{MA} & \textbf{SE} & \textbf{mAUC} & \textbf{Dice} & \textbf{IoU} \\
					\hline
					\textbf{U-Net \cite{r14}}& 0.7401 & 0.4548 & 0.4141 & 0.4574 & 0.5165 & 0.4262 & 0.2847\\
					\textbf{ResUNet \cite{r18}} & 0.7465 & 0.4587 & 0.4082 & 0.4977 & 0.5277 & 0.4312 & 0.2727 \\
                        \textbf{Att-UNet \cite{r19}} & 0.7529 & 0.3740 & 0.3832 & 0.5602 & 0.5177 & 0.4134 & 0.3248 \\
					\textbf{U-Net + SimAM \cite{r41}} & 0.7546 & 0.4583 & 0.4019  & 0.4596 & 0.5186 & 0.4352 & 0.2845 \\
                         \textbf{U-Net + CBAM \cite{r42}} & 0.7498 & 0.4423 & 0.4033 & 0.5134 & 0.5272 & 0.4341 & 0.2961 \\
                        \textbf{U-Net + SE \cite{r43}} & 0.7366 & 0.4534 &  0.3864 & 0.3956  & 0.4931 & 0.3661 & 0.2413 \\
					\hline
                        \textbf{L-Seg \cite{r51}} & 0.7945& 0.6374& 0.4627& 0.7113 & 0.6515 & - &  - \\\
                        \textbf{PSPNet \cite{r2}} & 0.5131& 0.2189& 0.1799& 0.4353 & 0.3369 & 0.2719 &  0.2156 \\
                        \textbf{CASENet \cite{r50}} & 0.7564 & 0.4462 & 0.3992 & 0.3275 & 0.4823 & - &  - \\
                        \textbf{HED \cite{r48}} & 0.7723 & 0.5084 & 0.4271 & 0.6673 & 0.5938 & - &  - \\
                        \textbf{FCRN \cite{r49}} & 0.5472 & 0.4200 & 0.3383 & 0.5154 & 0.4552 & - &  - \\
                        \textbf{DS2F \cite{r40}} & - & - & - & - & 0.5908 & 0.5413 & 0.3882 \\
                        \textbf{RILBP-YNet \cite{r12}} & 0.7858& 0.6914 & 0.3804& 0.7267 & 0.6586 & - &  - \\
                        \textbf{Trans2U-Net \cite{r13}} & 0.8925 & 0.6891 & 0.4929 & 0.6231 & 0.6744 & - &  - \\
                        \textbf{DeepLabv3+ \cite{r1}} & 0.7762 & 0.6157 & 0.2292 & 0.6403 & 0.5653 & 0.4847 &  0.3744 \\
                        \textbf{PMCNet \cite{r11}} & 0.8724 & 0.6705 & 0.4694 & 0.7111 & 0.6808 & \textbf{0.5602} &  0.4312 \\
                        \textbf{Proposed model} & 0.8566 & 0.6974 & 0.5032 & 0.7493 & \textbf{0.7016} & 0.5571 & \textbf{0.4368} \\
					\hline
				\end{tabular}
                 \hspace{20mm}
				
    \end{table*}
    
\section{\textcolor{IEEEblue1}{Conclusion and Future Work}}
In this work, we introduced a new attention mechanism that incorporates the principle of Fisher information to optimally differentiate between the salient and background feature spaces. In order to achieve precise and robust segmentation, the Wasserstein distance is utilized to help in the formulation of a closed-form calculation of the attention weights. We demonstrated enhanced efficacy in the segmentation of multiclass lesions by integrating the FIWAM modules into the U-Net backbone without increasing the network's parameters. The resulting light-weight deep attention model, with only 1.95 million parameters, effectively prioritizes lesion regions in contrast to the irrelevant background by the suitable choice of symmetrical attention weights that perform adaptive feature weighing. The potential for clinical application in the early diagnosis of DR is underscored by the superior segmentation results of the proposed attention network in comparison to the existing models using the benchmark fundus image datasets. In terms of future work, we will broaden the  scope of the proposed attention mechanism by extending its application across other imaging modalities.  We will focus on further improving the efficiency of our approach for real-time hardware integration and developing effective deployment strategies to make it viable for clinical settings.

\end{document}